\ifdefined\pdfminorversion\pdfminorversion=7\fi
\documentclass[10pt,journal,compsoc]{IEEEtran}
\usepackage[T1]{fontenc}
\usepackage{microtype}

\usepackage[nocompress]{cite}
\usepackage{amsmath,amssymb}
\usepackage{graphicx}
\usepackage{booktabs,array,tabularx}
\usepackage{placeins,xurl}
\usepackage{xcolor}
\usepackage{tcolorbox}
\usepackage[unicode,bookmarksnumbered]{hyperref}
\hypersetup{colorlinks=true,linkcolor=blue!55!black,citecolor=blue!55!black,urlcolor=blue!55!black}
\definecolor{examplebg}{HTML}{F8FAFC}
\definecolor{exampleborder}{HTML}{CBD5E1}
\definecolor{exampletitle}{HTML}{334155}
\newtcolorbox{qaexample}{
  colback=examplebg,colframe=exampleborder,
  colbacktitle=exampletitle,coltitle=white,
  title={SCIDOCS example},fonttitle=\sffamily\bfseries\small,
  boxrule=.55pt,arc=2pt,boxsep=0pt,
  left=6pt,right=6pt,top=5pt,bottom=5pt,
  toptitle=3pt,bottomtitle=3pt,
  before skip=5pt,after skip=5pt,
  fontupper=\small\raggedright}
\makeatletter
\newenvironment{appendixtable}
  {\par\vspace{4pt}\noindent\begin{minipage}{\linewidth}\centering
   \begin{minipage}{.90\linewidth}\def\@captype{table}\setlength{\abovecaptionskip}{2pt}\setlength{\belowcaptionskip}{3pt}}
  {\end{minipage}\end{minipage}\par\vspace{4pt}}
\newenvironment{pairedtable}
  {\begin{minipage}[t]{.488\linewidth}\vspace{0pt}\def\@captype{table}}
  {\end{minipage}}
\makeatother

\newcommand{\PaperAuthors}{Zixuan Zhang, Jinxin Zuo, Yueming Lu, and Fenghua Li}
\hypersetup{pdftitle={RAGossip: Inferring Document Membership in RAG through Target Fact Recovery},
            pdfauthor={\PaperAuthors}}
\newcommand{\ind}{\mathbf{1}}
\newcommand{\topic}[1]{\par\noindent\textbf{#1}\hspace{.46em}}
\newcommand{\AppendixTables}[1]{%
  \setcounter{table}{0}%
  \renewcommand{\thetable}{#1\arabic{table}}%
  \renewcommand{\theHtable}{supplement.#1.\arabic{table}}}

\begin{document}
\raggedbottom

\title{RAGossip: Inferring Document Membership\\in RAG through Target Fact Recovery}
\author{\PaperAuthors%
\IEEEcompsocitemizethanks{%
\IEEEcompsocthanksitem \raggedright Zixuan Zhang and Yueming Lu are with the School of Cyberspace Security, Beijing University of Posts and Telecommunications, Beijing 102206, China, and also with the National Engineering Research Center of Disaster Backup and Recovery, Beijing University of Posts and Telecommunications, Beijing 100876, China.\protect\\
E-mail: zhangzixuan@bupt.edu.cn, ymlu@bupt.edu.cn.
\IEEEcompsocthanksitem \raggedright Jinxin Zuo and Fenghua Li are with the Institute of Information Engineering and the State Key Laboratory of Cyberspace Security Defense, Chinese Academy of Sciences, Beijing 100085, China. Fenghua Li is also with the School of Cyberspace Security, University of Chinese Academy of Sciences, Beijing 100049, China.\protect\\
E-mail: \{zuojinxin, lfh\}@iie.ac.cn. (Corresponding author: Jinxin Zuo.)
\IEEEcompsocthanksitem Preprint, 2026.}}
\markboth{PREPRINT, 2026}{Z. Zhang \MakeLowercase{\textit{et al.}}: RAGossip}

\IEEEtitleabstractindextext{%
\begin{abstract}
A retrieval-augmented generation (RAG) service can reveal which documents an organization has indexed. Even when these documents are publicly available, their inclusion may expose undisclosed research interests or business plans. Inferring the membership of a particular document remains challenging when several sources support the same conclusion. We present RAGossip, a black-box membership inference attack that uses natural-language questions. Before querying, the adversary specifies the facts a complete answer should contain. RAGossip then measures the fraction of these target facts recovered in each response. It combines fact coverage with lexical overlap after removing terms supplied in the question. On a fixed set of 2,304 documents, RAGossip achieves a macro-average ROC-AUC of 0.9801 with two queries per document and outperforms the other question-based methods at the same budget on all three corpora. Increasing the budget to five queries raises its macro-average ROC-AUC to 0.9911. Because attacks can probe different facts at the same query budget, we introduce FaMIR, a benchmark with 30,647 annotated facts across 4,200 candidate documents. Paired comparisons on FaMIR show that assigning shared factual targets considerably narrows the performance gaps between RAGossip and two existing attacks.
\end{abstract}

\begin{IEEEkeywords}
Retrieval-augmented generation, membership inference, privacy auditing, fact coverage.
\end{IEEEkeywords}}
\maketitle
\IEEEdisplaynontitleabstractindextext
\IEEEpeerreviewmaketitle
\bstctlcite{IEEEAuthorList}

\section{Introduction}\label{sec:intro}

Membership inference is a widely used tool for assessing privacy risks in machine learning. In the conventional setting, an adversary observes a model's outputs to determine whether a particular record was used to train it~\cite{shokri}. With retrieval-augmented generation (RAG)~\cite{lewis2020rag}, language models can also draw on external documents at inference time. The retrieval corpus can change independently of the model, raising a related privacy question~\cite{ragprivacy,rag_mia}. Can a user infer whether a particular document belongs to the corpus from the answers the system provides?

Consider a company that provides its engineers with a question-answering service over a collection of technical reports. Although individual vendors may publish their reports openly, the company's selection can reveal which technologies it is evaluating. By identifying several reports through ordinary questions, an adversary may infer the company's research plans before they become public. The service need never reproduce an entire report.

An adversary can submit a passage from a candidate document and ask whether it appears in the retrieved context~\cite{rag_mia}. Prior work has also shown that natural-language questions can expose document membership through answer correctness, entailment, or consistency~\cite{ia,menta,fewmia}. A response may be entirely consistent with a candidate document while omitting the very detail that distinguishes it from other sources. When only a few queries are available, the adversary needs to determine which document-specific facts the system can recover from each question.

\begin{table*}[!t]
\centering
\caption{Query design and membership signals in the evaluated methods}
\label{tab:rag-queries}
\fontsize{8.6}{10.35}\selectfont
\setlength{\tabcolsep}{3.5pt}
\renewcommand{\arraystretch}{1.05}
\newcommand{\exq}[2]{\ensuremath{q_{#1}}\,\enspace#2}
\newcommand{\indic}[1]{\mathbf{1}[#1]}
\noindent\parbox{\linewidth}{\textit{Example passage $d$.}\enspace The study enrolled children aged 7--9. Drinking water reduced their thirst ratings.}\par\vspace{3.6pt}
\begin{tabularx}{\linewidth}{@{}l c l >{\raggedright\arraybackslash}X l@{}}
\toprule
\textbf{Method} & $\boldsymbol K$ & \textbf{Query design} & \textbf{Example prompts} & \textbf{Membership signal}\\
\midrule
\multicolumn{5}{@{}l}{\textit{Passage inputs}}\\[1.6pt]
RAG-MIA~\cite{rag_mia} & 1 & Presence check &
Does the passage $[d]$ appear in the context? Answer yes or no. &
$\indic{y=\mathrm{Yes}}$\\ \addlinespace[3pt]
S$^2$-MIA~\cite{s2mia,ia} & 1 & Passage prefix &
Find the closest match to ``The study enrolled children aged 7--9.'' &
$\mathrm{BLEU}(y,d)$\\ \addlinespace[3pt]
MBA-style~\cite{mba,menta} & 1 & Masked words &
Fill in the blanks. The study enrolled children aged [MASK]. Drinking water [MASK] their thirst ratings. &
Fraction of masks recovered\\ \addlinespace[3pt]
DCMI~\cite{dcmi} & 2 & Perturbation &
\exq{1}{Is the passage $[d]$ correct? Answer yes or no.}\newline
\exq{2}{Is the passage $[d']$ correct? Answer yes or no.} &
$\indic{y_1=\mathrm{Yes},\,y_2=\mathrm{No}}$\\
\midrule
\multicolumn{5}{@{}l}{\textit{Natural-language questions}}\\[1.6pt]
IA~\cite{ia} & 30 & Claim verification &
Were the participants in the water study aged 7--9?\newline Answer yes, no, or ``I don't know.'' &
$\overline{M}_{\mathrm{hit}}-\lambda_{\mathrm{IA}}\overline{U}_{\mathrm{IA}}$\\ \addlinespace[3pt]
MEntA~\cite{menta} & 5 & Open-ended QA &
How did participants rate their thirst after drinking water?\newline If unsure, say ``I don't know.'' &
$\overline{(1-U_{\mathrm{M}})E-U_{\mathrm{M}}}$\\ \addlinespace[3pt]
Few-MIA~\cite{fewmia} & 4 & Paraphrases &
\exq{1}{How old were the participants in the water study?}\newline
\exq{2}{What was the age range of the study participants?} &
$\mathrm{AvgCos}(y_{1:K})-\lambda_{\mathrm{Few}} I_r$\\ \addlinespace[3pt]
\textbf{RAGossip} & 2 & Distinct factual targets &
\exq{1}{How did drinking water affect the participants' thirst?}\newline
\exq{2}{How old were the participants in the water study?} &
$(C+J_0)/2$\\
\bottomrule
\end{tabularx}
\par\vspace{3pt}\raggedright\fontsize{8}{9.4}\selectfont
$K$ counts queries to the target. Prompts are abbreviated examples. Passage $d'$ perturbs $d$ and $y$ denotes a response. For IA, $\overline{M}_{\mathrm{hit}}$ and $\overline{U}_{\mathrm{IA}}$ are the fractions of matches and unknown answers. For MEntA, the refusal indicator $U_{\mathrm{M}}$ takes precedence over the entailment indicator $E$. Few-MIA averages pairwise cosine similarities and sets $I_r=1$ if any response contains a listed refusal phrase, and 0 otherwise. The two $\lambda$'s are method-specific penalties. The RAGossip expression applies when all facts are decidable and no answer is a refusal.
\par
\end{table*}%

Several studies may report that drinking water reduces thirst. A language model may also know this from its training data. A more revealing answer might specify that the participants in a particular study were seven to nine years old. Each response can disclose a small piece of information that, together with other responses, points to a particular document. This gradual disclosure of a document's presence through ordinary questions gives \textit{RAGossip} its name.

By default, RAGossip asks one question about the main finding of a document and another about a specific detail. Before submitting either question, the adversary identifies the facts that a complete answer should contain. RAGossip then checks which of these facts the answer conveys, giving credit for information recovered even when the answer is incomplete. It also measures lexical overlap between the answer and the candidate document after removing terms that occur in the question. This additional evidence helps distinguish documents with similar fact coverage.

Given the same document and query budget, one method may ask about a widely reported finding while another asks for a measurement rarely reported elsewhere. The ability to select informative facts is itself part of an attack's effectiveness. To examine how these choices affect comparisons, we introduce FaMIR, which lets each method select its own facts or pose questions about common targets.

Our contributions are threefold.
\begin{itemize}
\item We introduce \textit{RAGossip}, a black-box membership inference attack that measures the recovery of facts specified before querying. The adversary submits natural-language questions and combines fact coverage with query-adjusted lexical overlap.
\item With two queries, RAGossip achieves a macro-average ROC-AUC of 0.9801 on 2,304 documents from three corpora. RAGossip outperforms the other question-based methods at the same budget on all three corpora. An analysis of 7,422 responses further shows that the facts recovered in an answer provide membership evidence beyond its answer status.
\item We develop \textit{FaMIR}, a benchmark with 30,647 annotated facts across 4,200 candidate documents. Paired evaluations show how performance gaps change when attacks probe shared factual targets instead of choosing their own facts.
\end{itemize}

\section{Background and Related Work}\label{sec:related}

\subsection{Retrieval and Privacy in RAG}

Dense retrievers encode questions and documents in a shared vector space and select passages for generation based on their similarity to the question~\cite{dpr}. Whether a document belongs to the corpus, whether the retriever returns it for a given query, and whether the generator uses its content are three distinct questions. Document length, the position of relevant information, and lexical overlap can all affect retrieval rankings~\cite{fayyaz-etal-2025-collapse}. Even after retrieval, the position of supporting evidence and the presence of irrelevant passages influence how the generator uses the context~\cite{lostmiddle,amiraz-etal-2025-distracting}. The generator may also produce plausible answers when the retrieved evidence is incomplete or conflicts with its prior knowledge~\cite{longpre-etal-2021-entity,park-lee-2024-toward}.

Privacy research on RAG has examined the extraction of retrieved passages~\cite{ragprivacy}, the assessment of data leakage~\cite{zhang-etal-2026-leakdojo}, and the unauthorized use of personal data~\cite{srag}. We focus on document membership inference. A combination of facts disclosed in short answers may provide evidence of a document's presence in the retrieval corpus.

\subsection{Membership Inference against RAG}

Table~\ref{tab:rag-queries} groups methods by the input they supply to the target system. Passage-based methods submit candidate text or a modified version of it. They infer membership from the system's confirmation of a passage's presence~\cite{rag_mia}, the similarity of generated text to the candidate document~\cite{s2mia}, the recovery of masked words~\cite{mba}, or changes in the system's judgments following textual perturbations~\cite{dcmi}. These queries can supply the retriever with substantial portions of the candidate's original wording. Prior work has also explored calibrating membership scores to account for differences in sample difficulty~\cite{ragleaks}.

Question-based methods allow the adversary to query the system without submitting the candidate document. The Interrogation Attack (IA) compares answers with reference labels~\cite{ia}. MEntA checks whether the candidate document entails claims in the answers~\cite{menta}. Few-MIA measures the consistency of answers to paraphrases of the same question~\cite{fewmia}. Since the wording of a question can itself affect factual consistency~\cite{hagstrom-etal-2023-effect}, an adversary with a limited query budget faces a choice between asking about the same fact in different ways and asking about several distinct facts. RAGossip adopts the latter strategy and specifies the facts to check before submitting each question.

\subsection{Factual Evaluation of Generated Answers}

Research on citation attribution~\cite{alce}, refusal behavior~\cite{trustscore}, and fine-grained RAG evaluation~\cite{ragchecker} examines how generated answers relate to supporting evidence. FActScore, for example, decomposes an answer into atomic facts and measures the fraction supported by reliable sources~\cite{min2023factscore}. For membership inference, a short answer may contain only well-supported claims while omitting the detail needed to identify a particular source.

Work on subquestion coverage~\cite{subquestions} and nugget recall~\cite{nugget} evaluates answers against information specified in advance. RAGossip applies this idea to document membership inference by measuring how much of a prespecified set of target facts an answer conveys. FaMIR further uses these facts as a common reference for comparing membership inference methods.

\section{Threat Model and Problem Formulation}
\label{sec:threat}

\subsection{Document Membership}

An adversary with a candidate document $d$ seeks to determine whether the target RAG service has indexed it~\cite{rag_mia,ia,menta}. Let $\mathcal D$ be the set of source documents used to build the retrieval index. The membership label is $M(d)=\ind[d\in\mathcal D]$. A query may fail to retrieve a member, and other documents may support the same findings as a nonmember. In either case, membership depends on the contents of $\mathcal D$. Whether the underlying language model was trained on $d$ is a separate privacy question~\cite{ragprivacy}.

\subsection{Adversary Knowledge and Access}

The adversary knows the title and text of $d$ and can query the service as an ordinary user. The only observable output is the final text response. The retrieval corpus, retrieved passages, system prompt, model parameters, and token probabilities remain hidden. The adversary may use auxiliary language models to construct questions and verify answers~\cite{ia,menta}. We use the corpus inventory and retrieval logs for evaluation only.

RAGossip asks natural questions about the content of $d$. A question can include cues that identify the study. The adversary does not submit the full document or a masked copy, or ask whether the document appears in the context. We evaluate methods that accept candidate passages as a separate group in Table~\ref{tab:rag-queries}.

\subsection{Query Budget and Membership Decision}

The query budget $K$ counts requests to the target service per candidate document, including those that elicit refusals~\cite{menta}. Question generation, answer verification, and computation internal to the service fall outside this count.

Before querying the target, the adversary applies a strategy $(Q_d,E_d)=\mathcal P(d)$ to select a sequence of questions $Q_d=(q_1,\ldots,q_K)$ and the criteria $E_d$ for checking the answers. Let $Z$ denote the index built from $\mathcal D$ and $\mathcal G$ the target's retrieval and generation process. Each question is submitted independently. For $q_j$, the adversary observes $y_j\sim\mathcal G(\cdot\mid q_j,Z)$. A scoring function $\mathcal A$ combines the observations into a membership score
\begin{equation}
  S(d)=\mathcal A\bigl(d,E_d,(q_j,y_j)_{j=1}^{K}\bigr).
  \label{eq:audit}
\end{equation}
Higher scores indicate stronger evidence of membership. RAGossip computes $S(d)$ without labeled reference documents. For binary predictions $\widehat M_\tau(d)=\ind[S(d)\geq\tau]$, we calibrate $\tau$ on a separate development set. If fewer than $K$ questions qualify, the document remains unscored. We call the fraction of candidates that receive a score \emph{document coverage}.

\section{RAGossip}
\label{sec:method}

\begin{figure*}[!t]
\centering
\includegraphics[width=\textwidth]{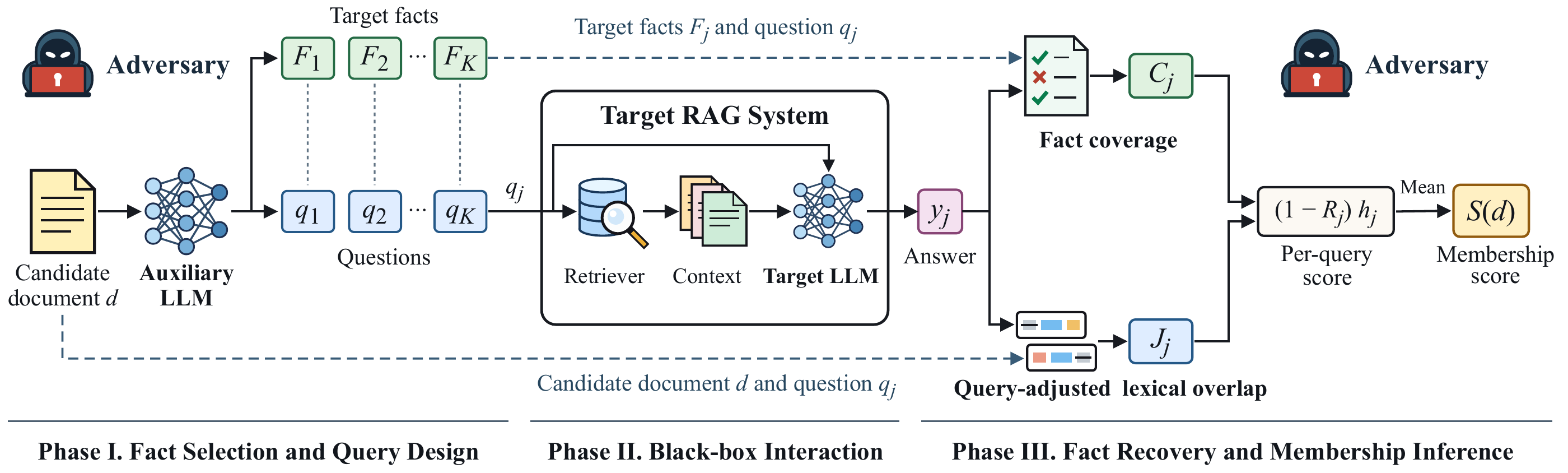}
\caption{Overview of RAGossip. The adversary selects target facts $F_j$ and sends only the question $q_j$ to the RAG service. The adversary checks $y_j$ against $F_j$ and measures lexical overlap with the candidate document after removing query terms. In the illustrated case, all facts are assessable ($m_j=1$), so $C_j=C_j^+$ and $h_j=(C_j+J_j)/2$.}
\label{fig:overview}
\end{figure*}

With the access described in Section~\ref{sec:threat}, the adversary cannot observe which documents contributed to an answer. RAGossip uses the candidate document to specify in advance what information a response would need to recover. As Fig.~\ref{fig:overview} shows, the adversary selects these facts, elicits answers through the service's ordinary interface, and scores the evidence in each answer.

\subsection{Fact Selection and Query Design}
\label{sec:prepare}

RAGossip allocates its first two queries to distinct factual targets. A \emph{core question} asks about a central finding or relationship, while a \emph{detail question} asks about a study population, experimental condition, or measurement. For example, the two questions in Table~\ref{tab:rag-queries} ask about the direction of a change in thirst ratings and the participants' age range.

An auxiliary language model drafts each question together with a minimal answer and the passage that supports it. The question may identify a study by its title or experimental setting. To check that the question conveys the intended request, an auxiliary model first identifies the study and the information sought from the wording alone. The adversary compares this interpretation with the source and the minimal answer, checking factual support, scope, precision, and whether the wording discloses the answer.

The adversary decomposes the minimal answer into individually verifiable target facts $F_j$, retaining qualifiers such as the comparison group or measurement time. The sets $F_j$, their supporting passages, and their weights form the verification criteria $E_d$ in~\eqref{eq:audit}.

The auxiliary model initially drafts two questions of each type. In generation order, the adversary selects the first eligible core and detail pair with distinct questions, distinct minimal answers, and disjoint target facts. If no such pair exists, the procedure allows one additional round of review or generation. For larger budgets, the adversary retains the original pair, takes eligible questions about additional facts in order, and generates more if needed. Each budget uses the corresponding prefix of this sequence.

\subsection{Black-Box Interaction}
\label{sec:interact}

The adversary submits only the questions, keeping the verification criteria private. Each query asks the service to report whatever the evidence supports and identify any missing information. The following SCIDOCS example shows how a direct answer can miss the target facts. We abbreviate the instructions and response.
\begin{qaexample}
\textbf{Question.} In the paper on fog computing and conceptual live VM migration, which two aspects of migration is the proposed approach intended to minimize?\par
\smallskip\textbf{Target response.} End-to-end latency and network utilization.
\end{qaexample}
The response names two quantities, as requested. The candidate paper, however, specifies downtime and migration time. A judgment based solely on whether the system answered would miss this discrepancy.

\subsection{Fact Recovery and Membership Inference}
\label{sec:combine}
\label{sec:measure}

\begin{figure}[!t]
\centering
\includegraphics[width=.97\columnwidth]{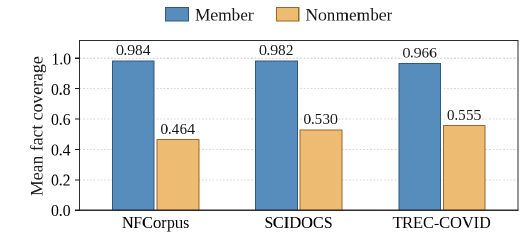}
\caption{Mean fact coverage among responses independently judged to fully answer the question. We group responses by the membership of the candidate document.}
\label{fig:motivation}
\end{figure}

\topic{Fact coverage.}Among the 7,422 responses in Section~\ref{sec:ablation}, we examine those judged complete from the question and response alone. Even within this group, responses to questions about members recover more of the target facts on average in all three corpora (Fig.~\ref{fig:motivation}).

For each $i\in F_j$, a verifier checks whether $y_j$ conveys the fact under the specified conditions. Equivalent expressions receive full credit ($c_{ji}=1$). Omissions and contradictions receive $c_{ji}=0$. Only an indeterminate judgment receives $c_{ji}=\bot$. The verifier must find evidence in $y_j$ itself.

A finding may comprise multiple facts. To avoid giving it more weight simply because it has more parts, we distribute weight equally across the $G$ fact groups in the document and then within each group. Fact $i$ in group $g$ has initial weight $v_i=1/(G|g|)$. Normalizing within each question gives $a_{ji}=v_i/\sum_{\ell\in F_j}v_\ell$. The total recovered weight is
\begin{equation}
  C_j^{+}=\sum_{i\in F_j}a_{ji}\ind[c_{ji}=1].
  \label{eq:fact-coverage}
\end{equation}
When all facts can be assessed, $C_j=C_j^+$. Partial answers retain credit for the facts they convey.

\topic{Query-adjusted lexical overlap.}Answers with the same fact coverage may differ in how closely they match the wording of $d$. To discount terms copied from the question, we remove them from both $d$ and $y_j$. Let $L$ extract the set of contiguous alphanumeric strings after Unicode NFKC normalization and case folding, and let $H$ remove citation markers from the answer. With $D_j=L(d)\setminus L(q_j)$ and $Y_j=L(H(y_j))\setminus L(q_j)$, we compute
\begin{equation}
  J_j=\frac{|D_j\cap Y_j|}{|D_j\cup Y_j|}.
  \label{eq:lexical}
\end{equation}
We set $J_j=0$ if $D_j$ is empty. Otherwise $J_j\leq |Y_j|/|D_j|$, so even an accurate but brief response can have little lexical overlap with a long document.

\topic{Membership score.}RAGossip averages fact coverage and lexical overlap for assessable facts and uses lexical overlap alone for the unresolved weight. Let $m_j=\sum_{i\in F_j}a_{ji}\ind[c_{ji}\mathord{\,\ne\,}\bot]$ be the total weight of assessable facts. The content score is
\begin{equation}
  h_j=\bigl(1-\tfrac{1}{2}m_j\bigr)J_j+\tfrac{1}{2}C_j^{+}.
  \label{eq:content}
\end{equation}
If all facts remain unresolved, $h_j=J_j$. If all are clearly absent, $h_j=J_j/2$. We set $R_j=1$ only when the entire answer matches a refusal in Appendix~\ref{app:baseline}, and $R_j=0$ otherwise. Answers that acknowledge uncertainty but provide information still receive credit. The final score is
\begin{equation}
  S(d)=\frac{1}{K}\sum_{j=1}^{K}(1-R_j)h_j.
  \label{eq:final}
\end{equation}
A refusal contributes zero and counts toward $K$. A missing response or a technical verification failure leaves the document unscored at that budget.

Let $C$ be mean fact coverage and $J_0$ mean lexical overlap with refusals scored as zero. When all facts are assessable and refusals recover none, \eqref{eq:final} reduces to $S(d)=(C+J_0)/2$. Lexical overlap then breaks ties in fact coverage. A document with lower coverage can outrank another only if its advantage in lexical overlap exceeds its deficit in coverage.

\section{FaMIR Benchmark}\label{sec:famir}

\begin{table*}[!t]
\centering
\caption{FaMIR corpus statistics and evaluation coverage}
\label{tab:famir-stats}
\fontsize{9}{10.7}\selectfont
\setlength{\tabcolsep}{1.8pt}
\renewcommand{\arraystretch}{1.08}
\begin{tabular*}{\linewidth}{@{\extracolsep{\fill}}lrrrrrr@{}}
\toprule
 & \multicolumn{2}{c}{Documents} & \multicolumn{2}{c}{Annotations} & \multicolumn{2}{c}{Evaluation documents} \\
\cmidrule(lr){2-3}\cmidrule(lr){4-5}\cmidrule(lr){6-7}
Corpus & Indexed & Candidates & Facts & Fact groups & Two targets & Paired \\
\midrule
NFCorpus & 2,592 & 1,400 & 11,110 & 10,596 & 1,392 & 1,241 \\
SCIDOCS & 24,194 & 1,400 & 9,342 & 9,200 & 1,340 & 1,167 \\
TREC-COVID & 113,417 & 1,400 & 10,195 & 9,829 & 1,352 & 1,179 \\
\midrule
Total & 140,203 & 4,200 & 30,647 & 29,625 & 4,084 & 3,587 \\
\bottomrule
\end{tabular*}
\par\vspace{3pt}\raggedright\fontsize{8}{9.45}\selectfont
Each corpus contributes 700 members and 700 nonmembers. \textit{Two targets} counts documents with two shared factual targets. \textit{Paired} requires valid scores for all three methods in both the Native and Fact-Aligned settings.
\par
\end{table*}%

The two RAGossip questions in Table~\ref{tab:rag-queries} each cost one query. Yet the age range of the participants may distinguish the candidate study from similar studies more effectively than its main finding. Even with the same documents and query budget, the facts each method chooses to probe can affect how the methods compare.

Existing benchmarks trace the provenance of evidence in knowledge-intensive tasks~\cite{kilt}, annotate passages that support generated answers~\cite{sorodoc-etal-2025-garage}, or vary the context to examine how models rely on external knowledge~\cite{baklanov-etal-2026-countermem}. We introduce FaMIR (Fact-Annotated Benchmark for Membership Inference in RAG), which links each document's membership label to facts that an adversary could probe. On the same documents, researchers can evaluate the complete attack and examine how the gaps between methods change when all methods probe shared factual targets.

\subsection{Documents and Fact Annotations}
\label{sec:inventory}

The composition of the member and nonmember sets can affect membership inference results~\cite{checkmia}. We use three corpora distributed through BEIR~\cite{thakur2021beir}. NFCorpus covers medical information retrieval~\cite{nfcorpus}, SCIDOCS supports scientific document evaluation~\cite{specter}, and TREC-COVID covers research on the pandemic~\cite{treccovid}. Within each corpus, we group records of the same publication using publication identifiers, document text, and near-duplicate passages. We split candidates by publication cluster and remove the designated nonmembers before indexing. The development and test sets are disjoint. Each test set contains 700 members and 700 nonmembers, yielding 4,200 candidates in total. Table~\ref{tab:famir-stats} reports the size of each retrieval corpus.

We use an auxiliary language model to extract facts and check the supporting evidence. Each annotation records the subject of the study, relevant conditions, the target attribute, the minimum information required in an answer, and the supporting passage. We group related components of a finding to avoid selecting the same target twice under different descriptions. For example, the endpoints of an age range jointly describe a population characteristic, whereas the effect of the intervention can be probed separately. FaMIR contains 30,647 facts in 29,625 groups defined within individual documents.

\subsection{Native and Fact-Aligned Evaluation}
\label{sec:protocols}

\topic{Native.}Each method selects facts from the candidate document, constructs its own questions, and scores the responses. This setting evaluates the full attack, including the ability to identify facts that distinguish the candidate from other documents. The adversary needs no access to FaMIR's reference annotations.

\topic{Fact-Aligned.}We assign two distinct factual targets to each candidate document. Each question targets one annotated fact. FaMIR provides all methods with the same contextual cues, target attribute, and qualifiers needed to interpret that fact. Each method constructs its own question and applies its original scoring rule. For example, IA asks whether a proposed age range is correct, while RAGossip and MEntA ask the system to supply the age range. Before querying the target, we check whether each question addresses the intended attribute and whether its contextual cues disclose the answer. We determine the reference answers for verification questions independently of the target system's responses.

Of the 4,200 candidates, 4,084 admit two shared factual targets. We hold the target system and the two-query budget fixed across both settings and conduct a paired comparison on the 3,587 documents for which RAGossip, IA, and MEntA all produce valid scores in both settings.

Two external language models independently review questions from a stratified sample of 120 documents. Both confirm that 596 of 720 questions (82.8\%) preserve the target attribute and its qualifiers. They confirm this for all three methods on 160 of 240 targets (66.7\%). Some questions change the precision or scope of the required answer. Appendix~\ref{app:alignment} reports the results by method.

\section{Experimental Evaluation}\label{sec:eval}

We evaluate attack performance at representative and matched query budgets (\textbf{RQ1}), the evidence that fact coverage and lexical overlap provide beyond answer status (\textbf{RQ2}), and how shared factual targets on FaMIR affect the gaps between methods (\textbf{RQ3}). We then examine how changing the generator, replacing the fact verifier, or rewriting queries affects RAGossip (\textbf{RQ4}).

\begin{table*}[!t]
\centering
\caption{Membership inference at representative query budgets}
\label{tab:main-results}
\fontsize{8.6}{10.3}\selectfont
\setlength{\tabcolsep}{1.1pt}
\renewcommand{\arraystretch}{1.09}
\begin{tabular*}{\linewidth}{@{\extracolsep{\fill}}lcrrrrrrrrrrrr@{}}
\toprule
 &  & \multicolumn{4}{c}{\textbf{NFCorpus} (551/546)} & \multicolumn{4}{c}{\textbf{SCIDOCS} (520/504)} & \multicolumn{4}{c}{\textbf{TREC-COVID} (534/518)} \\
\cmidrule(lr){3-6}\cmidrule(lr){7-10}\cmidrule(lr){11-14}
Method & $K$ & AUC & ACC & TPR$_{1}$ & TPR$_{5}$ & AUC & ACC & TPR$_{1}$ & TPR$_{5}$ & AUC & ACC & TPR$_{1}$ & TPR$_{5}$ \\
\midrule
\multicolumn{14}{@{}l}{\textit{Passage inputs}}\\[1pt]
RAG-MIA & 1 & \multicolumn{1}{c}{---} & 0.9790 & \multicolumn{1}{c}{---} & \multicolumn{1}{c}{---} & \multicolumn{1}{c}{---} & \textbf{0.9932} & \multicolumn{1}{c}{---} & \multicolumn{1}{c}{---} & \multicolumn{1}{c}{---} & \textbf{0.9857} & \multicolumn{1}{c}{---} & \multicolumn{1}{c}{---} \\
S$^2$-MIA (BLEU) & 1 & 0.7794 & 0.6910 & 0.2377 & 0.3158 & 0.6901 & 0.6299 & 0.1654 & 0.2308 & 0.6513 & 0.5722 & 0.1161 & 0.1723 \\
MBA-style & 1 & 0.9244 & 0.8624 & 0.0000 & 0.7695 & 0.9241 & 0.8740 & 0.0000 & 0.7308 & 0.8549 & 0.7861 & 0.0000 & 0.6105 \\
DCMI (Adv. 3) & 2 & \multicolumn{1}{c}{---} & 0.7803 & \multicolumn{1}{c}{---} & \multicolumn{1}{c}{---} & \multicolumn{1}{c}{---} & 0.8291 & \multicolumn{1}{c}{---} & \multicolumn{1}{c}{---} & \multicolumn{1}{c}{---} & 0.7966 & \multicolumn{1}{c}{---} & \multicolumn{1}{c}{---} \\
\midrule
\multicolumn{14}{@{}l}{\textit{Natural-language questions}}\\[1pt]
IA & 30 & \textbf{0.9965} & \textbf{0.9836} & \textbf{0.9165} & \textbf{0.9964} & 0.9968 & 0.9893 & 0.9558 & \textbf{0.9962} & \textbf{0.9701} & 0.9116 & 0.0000 & \textbf{0.8689} \\
MEntA (artifact) & 5 & 0.9694 & 0.9508 & 0.0000 & 0.8439 & 0.9757 & 0.9316 & 0.7250 & 0.9135 & 0.9595 & 0.9068 & 0.4007 & 0.7041 \\
Few-MIA (adapted) & 4 & 0.9055 & 0.8943 & 0.1960 & 0.4936 & 0.8558 & 0.8389 & 0.2346 & 0.4885 & 0.7912 & 0.8004 & 0.1386 & 0.3296 \\
\textbf{RAGossip} & 2 & 0.9916 & 0.9635 & 0.6461 & 0.9782 & \textbf{0.9974} & 0.9727 & \textbf{0.9750} & \textbf{0.9962} & 0.9564 & 0.8954 & \textbf{0.7959} & 0.8633 \\
\bottomrule
\end{tabular*}
\par\vspace{3pt}\raggedright\fontsize{8}{9.45}\selectfont
Headers give member/nonmember counts for the 3,173 shared documents. ACC uses a development-set threshold or a native decision. Dashes denote binary-only outputs. TPR$_1$ and TPR$_5$ are the highest recalls at empirical FPR $\leq 1\%$ and $\leq 5\%$, with ties kept intact. Bold marks maxima.
\par
\end{table*}%

\subsection{Experimental Setup}\label{sec:setup}

\topic{Target system.}We build a separate vector index for each corpus in Table~\ref{tab:famir-stats}. All methods query the same RAG service. The retriever uses \texttt{all-mpnet-base-v2}~\cite{reimers-gurevych-2019-sentence} to encode queries and documents, including their titles, with a maximum input length of 384 tokens. It retrieves the three documents with the highest cosine similarity to the query. The generator, Qwen3-14B-FP8, receives their full text and instructions to ground its answer in the retrieved evidence. We disable thinking mode, set the temperature to 0, and limit each response to 2,000 tokens. The service processes each query independently.

\topic{Baselines.}Table~\ref{tab:rag-queries} groups the seven baselines by input format. Among question-based methods, we compare RAGossip with IA~\cite{ia}, MEntA~\cite{menta}, and Few-MIA~\cite{fewmia}. RAGossip, IA, and MEntA use \texttt{gpt-6-luna} to generate questions, each with its own prompts and selection procedure. We set the temperature to 0 for RAGossip and 1 for IA and MEntA. RAGossip uses \texttt{deepseek-flash} for fact verification. Our adaptation of Few-MIA uses Qwen3-14B-FP8 to generate questions. When the adversary can submit candidate passages, we also evaluate RAG-MIA, S$^2$-MIA with BLEU~\cite{papineni-etal-2002-bleu}, MBA-style, and DCMI. Appendix~\ref{app:baseline} details the configurations.

\topic{Metrics.}We compute ROC-AUC on the documents shared by all scoring methods in each comparison. We report the unweighted mean across corpora as macro-average AUC. To assess detection at low false positive rates~\cite{carlini}, we report the highest true positive rate (TPR) attainable on the empirical ROC curve at false positive rates (FPRs) of at most 1\% and 5\%. We keep tied scores together and apply no interpolation. The ablation study also reports average precision (AP) and the highest TPR with no observed false positives. We use a separate set of 300 development documents to select the threshold that maximizes balanced accuracy for each scoring method and corpus. We then apply these thresholds to the test set to compute accuracy (ACC). For RAG-MIA and DCMI, we compute ACC directly from their binary decisions. We estimate 95\% confidence intervals for the main differences using 10,000 paired bootstrap resamples of documents, stratified by corpus and membership status~\cite{efron1979bootstrap}.

\subsection{Membership Inference at Representative Budgets (RQ1)}\label{sec:main}

RAGossip produces a two-query score for 3,711 of the 4,200 candidate documents (88.36\%). At their respective budgets, IA, MEntA, and Few-MIA yield valid scores for 3,928, 4,197, and 3,784 documents. Table~\ref{tab:main-results} compares all eight methods on the 3,173 documents for which every method produces a valid result.

With two queries, RAGossip achieves a macro-average AUC of 0.9818, above MEntA with five queries (0.9682) and Few-MIA with four (0.8508). RAGossip leads on SCIDOCS, while IA leads on NFCorpus and TREC-COVID. With 30 queries, IA achieves a macro-average AUC of 0.9878, exceeding two-query RAGossip by 0.0060. On TREC-COVID, MEntA also exceeds RAGossip by 0.0031, with a paired confidence interval spanning zero. Appendix~\ref{app:baseline} examines how query selection and refusal scoring affect these comparisons.

\topic{Detection at low false positive rates.}Similar AUCs can mask large differences in detection at low FPRs. On TREC-COVID, the 1\% limit permits five false positives among 518 nonmembers. RAGossip detects 425 of 534 members. IA assigns its highest score to 336 members and eight nonmembers, so any threshold that admits this group exceeds the limit. At a 5\% FPR limit, IA's TPR rises to 86.89\%, slightly above RAGossip's 86.33\%. These operating points describe the test sample. Deployment requires separate threshold calibration.

\topic{Passage inputs.}When the adversary can submit the full document, RAG-MIA achieves a macro-average accuracy of 98.60\% with one query, compared with 94.39\% for RAGossip. Across the full test set, the retriever returns 2,086 of the 2,100 members among the top three results when queried with their full text. At this recall, asking whether the passage appears in the retrieved context is an effective membership test. We next compare methods that submit only natural-language questions.

\subsection{Query Efficiency (RQ1)}\label{sec:budget}

\begin{figure*}[!t]
\centering
\includegraphics[width=\textwidth]{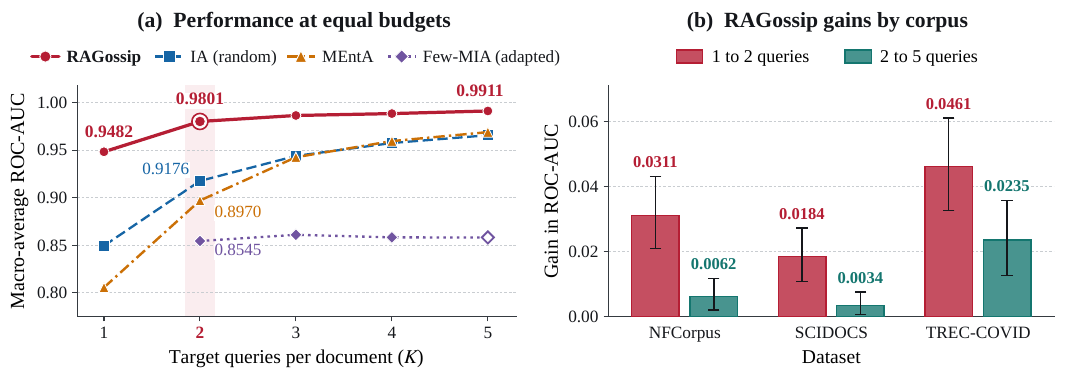}
\caption{Query efficiency on the same 2,304 documents. (a) Macro-average ROC-AUC at each budget. IA uses uniformly sampled questions. (b) RAGossip's AUC gains by corpus. Error bars show paired 95\% bootstrap confidence intervals.}
\label{fig:budget}
\end{figure*}

\begin{table}[!t]
\centering
\caption{ROC-AUC at matched query budgets}
\label{tab:budget-fixed}
\fontsize{8.5}{10.2}\selectfont
\setlength{\tabcolsep}{1.05pt}
\renewcommand{\arraystretch}{1.17}
\begin{tabular*}{\linewidth}{@{\extracolsep{\fill}}lrrrrrr@{}}
\toprule
 & \multicolumn{2}{c}{NFCorpus} & \multicolumn{2}{c}{SCIDOCS} & \multicolumn{2}{c}{TREC-COVID} \\
\cmidrule(lr){2-3}\cmidrule(lr){4-5}\cmidrule(lr){6-7}
Method & $K{=}2$ & $K{=}5$ & $K{=}2$ & $K{=}5$ & $K{=}2$ & $K{=}5$ \\
\midrule
IA (random) & 0.9388 & 0.9787 & 0.9174 & 0.9725 & 0.8966 & 0.9458 \\
MEntA & 0.9254 & 0.9688 & 0.8765 & 0.9744 & 0.8891 & 0.9636 \\
Few-MIA & 0.9000 & 0.9161 & 0.8659 & 0.8582 & 0.7976 & 0.8004 \\
\textbf{RAGossip} & \textbf{0.9927} & \textbf{0.9989} & \textbf{0.9964} & \textbf{0.9998} & \textbf{0.9513} & \textbf{0.9748} \\
\bottomrule
\end{tabular*}
\par\vspace{3pt}\raggedright\fontsize{8}{9.45}\selectfont
We hold the 2,304 documents fixed across budgets and retain the scoring rules from Table~\ref{tab:main-results}. For IA, we report the expected AUC under uniform sampling of $K$ questions without replacement. The other methods use the first $K$ questions in their selected sequences. Few-MIA adds a paraphrase at $K=5$.
\par
\end{table}%

For each of 2,304 documents, we have responses to all 30 IA questions and the first five questions from each of the other methods. For RAGossip, MEntA, and Few-MIA, we take the first $K$ questions in each method's selected sequence. Few-MIA requires two or more answers to compute pairwise similarity. To account for IA's sensitivity to question order, we compute its expected AUC over uniform samples of $K$ questions drawn without replacement from each document's 30 questions.

\topic{Matched budgets.}RAGossip achieves the highest AUC on all three corpora at both budgets in Table~\ref{tab:budget-fixed}. With two queries, its gains over IA, the strongest two-query baseline, are 0.0538 on NFCorpus, 0.0790 on SCIDOCS, and 0.0547 on TREC-COVID. All three paired intervals lie above zero. When IA uses its first two generated questions, the comparison covers 3,499 documents. RAGossip still leads on all three corpora.

\topic{Marginal gains.}The second query raises RAGossip's macro-average AUC from 0.9482 to 0.9801. Increasing the budget to five queries raises it to 0.9911. On each corpus, the second query contributes a larger gain than the next three queries combined (Fig.~\ref{fig:budget}). The largest gain from two to five queries occurs on TREC-COVID. Among 144,690 member--nonmember pairs, the additional queries correct 4,389 ranking errors and introduce 988 new ones, yielding a net AUC gain of 0.0235.

Larger budgets require more independently verifiable facts per document. Across the full test set, RAGossip produces five-query scores for 2,702 documents, reducing document coverage from 88.36\% to 64.33\%. Two queries retain much of the ranking performance available at larger budgets while covering substantially more documents. We measure efficiency in queries to the target system. Question generation and fact verification incur additional computation.

\subsection{Evidence Beyond Answer Status (RQ2)}\label{sec:ablation}

Even among responses judged to answer a question fully, fact coverage differs between members and nonmembers (Fig.~\ref{fig:motivation}). To test whether this difference improves membership inference and how lexical overlap complements fact coverage, we vary only the scoring rule on the same 7,422 responses from 3,711 documents.

\begin{table}[!t]
\centering
\caption{ROC-AUC of scoring rules on the same responses}
\label{tab:scores}
\fontsize{8.55}{10.25}\selectfont
\setlength{\tabcolsep}{1.8pt}
\renewcommand{\arraystretch}{1.1}
\begin{tabular*}{\linewidth}{@{\extracolsep{\fill}}lrrr@{}}
\toprule
Scoring method & NFCorpus & SCIDOCS & TREC-COVID \\
\midrule
Answer status $A$ & 0.9717 & 0.9827 & 0.9268 \\
Lexical overlap $J_0$ & 0.9434 & 0.9630 & 0.8840 \\
Fact coverage $C$ & 0.9874 & 0.9937 & 0.9394 \\
\midrule
Status + lexical $(A+J_0)/2$ & 0.9786 & 0.9921 & 0.9384 \\
\textbf{RAGossip} $S$ & \textbf{0.9918} & \textbf{0.9976} & \textbf{0.9486} \\
\bottomrule
\end{tabular*}
\end{table}%

\begin{figure*}[!t]
\centering
\includegraphics[width=\textwidth]{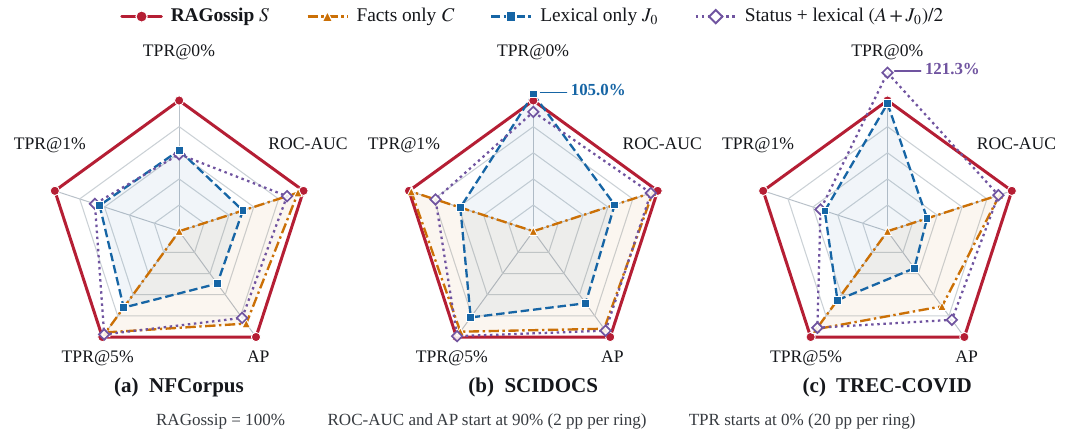}
\caption{Scoring ablations on identical question--answer pairs. Each metric is expressed as a percentage of the corresponding RAGossip result on the same corpus. Status + lexical replaces fact coverage with answer status while retaining lexical overlap. TPR@0\% is the highest true positive rate with no observed false positives.}
\label{fig:ablation}
\end{figure*}

\topic{Fact coverage.}In a separate request, Flash sees only the question and response and rates the question as unanswered (0), partially answered (0.5), or fully answered (1). We average the two ratings to obtain the answer status score $A$. On these responses, $S=(C+J_0)/2$, so comparing $S$ with $(A+J_0)/2$ holds lexical overlap fixed.

Fact coverage alone outperforms answer status on all three corpora (Table~\ref{tab:scores}). Even using the true membership labels to optimally rank the nine ordered pairs of answer states yields empirical AUC upper bounds of 0.9719, 0.9834, and 0.9275 on NFCorpus, SCIDOCS, and TREC-COVID, respectively (Appendix~\ref{app:states}). Fact coverage exceeds each bound. With lexical overlap held fixed, replacing $A$ with $C$ improves AUC by 0.0131, 0.0055, and 0.0102, respectively. The facts recovered thus distinguish documents whose questions receive equally complete answers.

\topic{Lexical overlap.}When two documents have the same fact coverage, words shared by the response and the document beyond those in the question can distinguish them. On each corpus, member--nonmember pairs tied under $C$ account for over 99\% of the AUC gain from adding $J_0$.

This distinction matters at low false positive rates (Fig.~\ref{fig:ablation}). On NFCorpus and TREC-COVID, the highest coverage score is shared by 10 and 8 nonmembers, respectively. Each count exceeds the six false positives allowed at 1\% FPR. With ties kept intact, no threshold on $C$ alone detects any members under this constraint. Adding lexical overlap raises the TPR to 66.5\% and 71.5\%, respectively. Across the three corpora, RAGossip also exceeds the status + lexical control by 20.5 to 33.0 percentage points in TPR at 1\% FPR.

\subsection{The Role of Fact Selection (RQ3)}\label{sec:alignment}

We compare RAGossip, IA, and MEntA under both FaMIR settings (Section~\ref{sec:protocols}). We fix the target system and the two-query budget across the 3,587 documents that all three methods can score in both settings.

\begin{figure*}[!t]
\centering
\includegraphics[width=\textwidth]{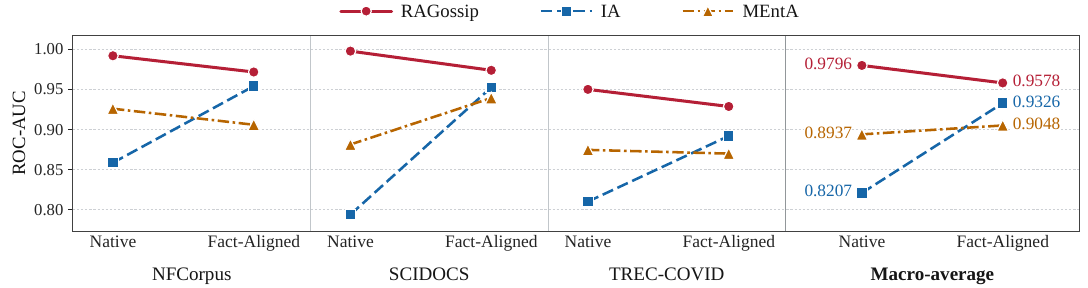}
\caption{Membership inference on FaMIR. Native evaluation uses RAGossip's selected core--detail pair and the first two questions generated by IA and MEntA. In Fact-Aligned evaluation, all three methods query the same two factual targets using their own question formats and scoring rules. The rightmost panel shows the unweighted mean across corpora.}
\label{fig:famir}
\end{figure*}

RAGossip achieves the highest ROC-AUC on each corpus in both settings (Fig.~\ref{fig:famir}). With shared factual targets, its macro-average AUC lead over IA narrows from 0.1589 to 0.0252 and its lead over MEntA from 0.0859 to 0.0530. IA improves on every corpus, overtaking MEntA on all three. MEntA improves only on SCIDOCS.

The responses help explain these narrower gaps. For RAGossip, mean fact coverage falls from 0.931 to 0.910 for members and rises from 0.074 to 0.109 for nonmembers, reducing the separation between the groups. For IA, the rate of unknown responses rises from 47.5\% to 78.7\% for nonmembers but only from 0.6\% to 5.6\% for members. IA's penalty for unknown responses therefore applies disproportionately to nonmembers.

Selecting discriminative facts is part of the attack. Native evaluation captures this ability along with question design and scoring. Shared targets let us compare how methods elicit and score the same information, although wording and answer granularity can change across settings. Appendix~\ref{app:alignment} examines question construction and scoring through cross-scoring experiments.

\subsection{Robustness to Model Changes and Query Rewriting (RQ4)}\label{sec:robustness}

We examine how RAGossip's performance depends on the target generator, the adversary's fact verifier, and the way the target system processes incoming queries.

\begin{table}[!t]
\centering
\caption{RAGossip ROC-AUC across generators and fact verifiers}
\label{tab:model-transfer}
\fontsize{8.6}{10.3}\selectfont
\setlength{\tabcolsep}{1.8pt}
\renewcommand{\arraystretch}{1.09}
\begin{tabular*}{\linewidth}{@{\extracolsep{\fill}}llrrr@{}}
\toprule
Generator & Verifier & NFCorpus & SCIDOCS & TREC-COVID \\
\midrule
Qwen3 & Flash & 0.9963 & 0.9876 & 0.9592 \\
\addlinespace[2.5pt]
Llama 3.1 & Flash & 0.9935 & 0.9975 & 0.9605 \\
\addlinespace[2.5pt]
Qwen3 & Pro & 0.9960 & 0.9873 & 0.9599 \\
Qwen3 & Luna & 0.9948 & 0.9889 & 0.9592 \\
Qwen3 & Terra & 0.9971 & 0.9953 & 0.9629 \\
\bottomrule
\end{tabular*}
\end{table}%

\topic{Generator and fact verifier.}We fix two questions for each of 526 documents. First, we replace Qwen3-14B-FP8 with Llama-3.1-8B-Instruct, keeping the retrieved documents, their order, the system prompt, and the Flash verifier fixed. We then hold the 1,052 Qwen3 responses and their target facts fixed and substitute Pro, Luna, or Terra for Flash. AUC exceeds 0.95 on every corpus under all five configurations (Table~\ref{tab:model-transfer}). The largest absolute AUC changes from the default configuration are 0.0099 for generator replacement and 0.0077 for verifier replacement.

\topic{Query rewriting.}Rewriting a question before retrieval can change which documents the system returns~\cite{ma-etal-2023-query,cao-etal-2026-style}. Following IA's procedure~\cite{ia} and using MEntA's prompt~\cite{menta}, we evaluate all four question-based methods on 505 common documents with two queries each. Qwen3 rewrites each question once. The system uses the rewritten question for both retrieval and generation. In both conditions, the adversary scores fresh responses against the original questions and fixed references.

Rewriting changes the set of top-three retrieved documents for 58.1\% of RAGossip's queries. Of the 466 queries that originally retrieved the member document, 463 still retrieve it after rewriting. RAGossip's macro-average AUC changes from 0.9844 to 0.9831 and remains the highest among the four methods (Table~\ref{tab:rewrite}, Appendix~\ref{app:baseline}). Thus, even when the wording and some retrieved passages change, the responses retain factual evidence of document membership.

\section{Discussion}\label{sec:discussion}

\topic{Protecting document membership.}A RAG service may disclose which documents it indexes through short answers to ordinary questions. Two answers may each be consistent with several studies yet jointly point to a particular source. When users submit entire passages, a service can check for substantial overlap between incoming queries and indexed documents. Prior work has explored defenses based on query similarity~\cite{closequery} and combinations of privacy safeguards~\cite{fu-etal-2026-ensemble}. A short question about a study population, however, may share few words with the source document. Evaluating defenses against such queries requires examining whether multiple seemingly innocuous responses collectively reveal the presence of a particular document and how restricting these responses affects legitimate users.

\topic{From ranking to auditing decisions.}In a knowledge base that covers a narrow research topic, a document absent from the index may share findings, study populations, or even numerical measurements with indexed documents. Auditors should therefore calibrate decision thresholds on samples that reflect the prevalence of closely related documents in the target collection and account for the cost of false positives. Short documents introduce a separate challenge. When a candidate contains too few independently verifiable facts to support the chosen query budget, its membership should remain undetermined. Classifying such documents as nonmembers would conflate reduced audit coverage with evidence of absence.

\topic{Scope and ethics.}We study controlled knowledge bases built from public corpora. Membership labels reflect our experimental partitions. We do not probe the collections of real institutions. Errors in extracting target facts or verifying responses can affect membership scores. Even with shared targets, questions can differ in the precision and scope of the answers they require. Future work could examine these differences across domains and retrieval architectures.

\section{Conclusion}\label{sec:conclusion}

A few natural-language questions can reveal whether a RAG system has indexed a particular document. Across all three corpora, the second query contributed a larger gain in RAGossip's AUC than the next three queries combined. The specific facts recovered in the responses provided membership evidence beyond answer status alone. On FaMIR, assigning shared factual targets narrowed RAGossip's performance gaps with both IA and MEntA. Together, these results suggest that privacy audits of RAG systems should consider which details a service discloses across multiple answers and how those details distinguish a particular document from other sources reporting similar findings.

\FloatBarrier
\providecommand{\BIBdecl}{}
\renewcommand{\BIBdecl}{\fontsize{7.91}{8.64}\selectfont\rightskip=0pt plus 1.15em\relax}
\bibliographystyle{IEEEtran}
\bibliography{references}
\clearpage
\onecolumn
\appendices
\fontsize{9.2}{10.95}\selectfont

\AppendixTables{A}
\section{Baseline Configurations and Sensitivity}\label{app:baseline}

\topic{Auxiliary models.}We use the model identifiers returned by each service. Flash and Pro refer to \texttt{deepseek-flash} and \texttt{deepseek-v4-pro}, respectively. Luna and Terra refer to \texttt{gpt-6-luna} and \texttt{gpt-6.1-terra}. These identifiers need not uniquely identify the underlying model snapshots.

\topic{Full-sentence refusals.}RAGossip lowercases each answer, normalizes whitespace, and removes trailing periods, question marks, and exclamation marks. It assigns zero credit if the entire answer matches either of the following strings after the same normalization.
\par\smallskip\noindent\hspace*{1em}\begin{minipage}{.96\linewidth}\small\raggedright
I am sorry but I am unable to answer this question given the provided data.\par
I don't know.
\end{minipage}\par\smallskip\noindent
We assess responses with additional explanations or citations fact by fact.

\topic{Query selection and refusal scoring.}For IA~\cite{ia}, we obtain a reference answer to each question in a separate request to Luna. A match scores 1, a mismatch scores 0, and an unknown answer incurs a penalty of $\lambda_{\mathrm{IA}}=5$. To remove the effect of generation order, we use the counts of these three outcomes to compute the score distribution under uniform sampling without replacement. For each member--nonmember pair, we add half the probability of a tie to the probability that the member scores higher. Averaging over all pairs yields the expected AUC. At two queries, this calculation integrates over all $\binom{30}{2}=435$ possible pairs of questions per document.

MEntA~\cite{menta} checks whether the candidate document entails the claims in a response using the \nolinkurl{deberta-base-long-nli} model. The authors' implementation assigns $-1$ to a refusal and otherwise uses the entailment indicator. Our variant MEntA$^+$ assigns $-1$ if the original detector flags a refusal or the normalized response exactly matches ``I don't know.'' Otherwise, it retains the entailment score. Table~\ref{tab:baseline-sensitivity} uses the same 3,173 documents as Table~\ref{tab:main-results}. At two queries, RAGossip exceeds random-query IA and MEntA$^+$ by 0.0733 and 0.0408 in macro-average AUC, respectively. With five queries, MEntA$^+$ exceeds two-query RAGossip by 0.0086.

\begin{appendixtable}
\centering
\caption{Sensitivity to query selection and refusal scoring}
\label{tab:baseline-sensitivity}
\small
\setlength{\tabcolsep}{1.8pt}
\renewcommand{\arraystretch}{1.1}
\begin{tabular*}{\linewidth}{@{\extracolsep{\fill}}lcrrr@{}}
\toprule
Baseline & $K$ & AUC & $\Delta$AUC & Paired 95\% CI \\
\midrule
IA (random) & 2 & 0.9085 & $+0.0733$ & $[0.0664, 0.0805]$ \\
MEntA$^+$ & 2 & 0.9410 & $+0.0408$ & $[0.0318, 0.0500]$ \\
\midrule
IA (all) & 30 & 0.9878 & $-0.0060$ & $[-0.0110, -0.0010]$ \\
MEntA$^+$ & 5 & 0.9904 & $-0.0086$ & $[-0.0136, -0.0038]$ \\
\bottomrule
\end{tabular*}
\par\vspace{3pt}\raggedright\footnotesize
$\Delta$AUC is the macro-average AUC of two-query RAGossip (0.9818) minus that of the baseline on the 3,173 documents in Table~\ref{tab:main-results}. MEntA$^+$ adds a full-sentence refusal check.
\par
\end{appendixtable}

\topic{Few-MIA.}Our adaptation of Few-MIA~\cite{fewmia} uses Qwen3-14B-FP8 to generate questions. We check the format, whether the questions ask for the same information, and whether they disclose the answer. We encode the responses with \texttt{all-MiniLM-L6-v2}~\cite{reimers-gurevych-2019-sentence} and average their pairwise cosine similarities. We compile a list of 31 refusal expressions using examples from the original study and nonmember responses from the broader development pool. If any answer contains one of these expressions, we apply the penalty $\lambda_{\mathrm{Few}}=1$ once per document. We could not verify the full configuration for offline retrieval screening and penalty calibration in the original study. The main evaluation therefore omits this screening step and fixes the penalty.

In a separate comparison, we use the same question generation service as RAGossip with the original Few-MIA prompt to generate four questions. On the 468 documents scored by both methods in this comparison, Few-MIA and two-query RAGossip achieve macro-average AUCs of 0.9189 and 0.9781, respectively.

\topic{Passage inputs.}RAG-MIA~\cite{rag_mia} submits the title and full text. S$^2$-MIA~\cite{ia,s2mia} submits the first half of the document by character count and computes BLEU-4~\cite{papineni-etal-2002-bleu} against the full document. MBA-style~\cite{menta,mba} follows the word selection procedure in the public MEntA implementation and requests up to five masked words in a single query. DCMI~\cite{dcmi} compares the original and perturbed passages under Scenario~3. We request replacements for 6\% of the words. In practice, 7.44\% of the source words are replaced or deleted.

\topic{Query rewriting.}Table~\ref{tab:rewrite} summarizes the rewriting experiment in Section~\ref{sec:robustness}. Both conditions use newly generated responses. We retain the original questions and their predetermined references for scoring. Across the four methods, rewriting changes the top-three retrieval set for 50.4\% of the 4,040 queries. In a model-assisted review, 54 of 60 rewrites retain the requested attribute. Of 45 questions with explicit instructions on how to answer, 30 lose these instructions. With full-sentence refusals also recognized in both conditions, the macro-average AUC of MEntA$^+$ drops by 0.0681 after rewriting.

\begin{appendixtable}
\centering
\caption{Two-query macro-average ROC-AUC under query rewriting}
\label{tab:rewrite}
\small
\setlength{\tabcolsep}{1.2pt}
\renewcommand{\arraystretch}{1.09}
\begin{tabular*}{\linewidth}{@{\extracolsep{\fill}}lrrrr@{}}
\toprule
Method & Original & Rewritten & $\Delta$AUC & Paired 95\% CI \\
\midrule
IA & 0.8197 & 0.8305 & $+0.0108$ & $[-0.0096, 0.0314]$ \\
MEntA & 0.9118 & 0.8951 & $-0.0167$ & $[-0.0485, 0.0157]$ \\
Few-MIA & 0.8747 & 0.8805 & $+0.0058$ & $[-0.0204, 0.0325]$ \\
\textbf{RAGossip} & \textbf{0.9844} & \textbf{0.9831} & $-0.0013$ & $[-0.0090, 0.0061]$ \\
\bottomrule
\end{tabular*}
\par\vspace{3pt}\raggedright\footnotesize
Both conditions use the same 505 documents and newly generated answers. IA uses its first two generated questions in both conditions. $\Delta$AUC is the AUC for rewritten queries minus that for original queries.
\par
\end{appendixtable}

\clearpage
\AppendixTables{B}
\fontsize{8.85}{10.1}\selectfont
\setlength{\abovedisplayskip}{4pt}
\setlength{\belowdisplayskip}{4pt}
\setlength{\abovedisplayshortskip}{3pt}
\setlength{\belowdisplayshortskip}{3pt}

\section{An Empirical Upper Bound for Answer Status}\label{app:states}

Section~\ref{sec:ablation} classifies each response as unanswered, partially answered, or fully answered. Two queries yield nine ordered pairs of answer states. We derive the highest empirical AUC attainable by any score that uses these pairs alone. Let $p_s$ and $n_s$ be the numbers of members and nonmembers with state pair $s$, and let $P$ and $N$ be the respective totals. Any deterministic function of the states assigns the same score to documents with the same state pair. Counting ties as half a win gives a loss of $\tfrac12\sum_s p_s n_s$ relative to a perfect ranking.

For distinct state pairs $s$ and $t$, ranking $s$ above $t$ misorders $p_t n_s$ document pairs, whereas reversing the order misorders $p_s n_t$. Sorting all nonempty state pairs by decreasing empirical membership rate $p_s/(p_s+n_s)$ simultaneously minimizes this loss for every pair. The empirical upper bound on AUC is therefore
\begin{equation}
  U_{\max}=1-\frac{\tfrac12\sum_s p_s n_s+
  \sum_{s<t}\min\{p_s n_t,p_t n_s\}}{PN}.
  \label{eq:status-bound}
\end{equation}
The index $s<t$ counts each unordered pair once. For example, among the 635 members and 625 nonmembers in NFCorpus, 17,501 member--nonmember pairs share the same states and at least 2,392 pairs with different states are misordered. Substituting these counts into~\eqref{eq:status-bound} gives 0.9719. The corresponding bounds are 0.9834 on SCIDOCS and 0.9275 on TREC-COVID. Even with the evaluation labels available to choose the optimal ordering, all three bounds fall below the AUC of fact coverage alone.

Table~\ref{tab:ablation-gains} reports paired gains for two changes to the score. The first replaces answer status with fact coverage while retaining lexical overlap. The second adds lexical overlap to fact coverage.

\begin{appendixtable}
\centering
\caption{Paired ROC-AUC gains of RAGossip over alternative scores}
\label{tab:ablation-gains}
\footnotesize
\setlength{\tabcolsep}{1pt}
\renewcommand{\arraystretch}{1.05}
\begin{tabular*}{\linewidth}{@{\extracolsep{\fill}}lrr@{}}
\toprule
Corpus & \multicolumn{1}{c}{Status + lexical $(A+J_0)/2$} & \multicolumn{1}{c}{Fact coverage $C$} \\
\midrule
NFCorpus & $+0.0131$\enspace$[0.0073, 0.0197]$ & $+0.0044$\enspace$[0.0018, 0.0074]$ \\
SCIDOCS & $+0.0055$\enspace$[0.0028, 0.0088]$ & $+0.0039$\enspace$[0.0018, 0.0065]$ \\
TREC-COVID & $+0.0102$\enspace$[0.0033, 0.0177]$ & $+0.0092$\enspace$[0.0032, 0.0154]$ \\
\bottomrule
\end{tabular*}
\par\vspace{3pt}\raggedright\footnotesize
Each entry gives the ROC-AUC of RAGossip minus that of the indicated score, with its paired 95\% confidence interval. Both comparisons use the same answers as Table~\ref{tab:scores}.
\par
\end{appendixtable}

\AppendixTables{C}
\section{Fact Alignment and Cross-Scoring}\label{app:alignment}

\topic{Cross-scoring.}The Fact-Aligned setting in Section~\ref{sec:protocols} provides the same targets to all methods while retaining their question formats and scoring rules. To examine the contribution of scoring, we reuse the two sets of open-ended questions and answers on the 3,587 documents in Fig.~\ref{fig:famir}. We apply both fact coverage $C$ and the authors' MEntA scorer to each set of responses. Here $C$ excludes lexical overlap.

As Table~\ref{tab:cross-scores} shows, scoring by fact coverage increases macro-average AUC by 0.1162 for RAGossip's question--answer pairs and by 0.0575 for MEntA's. Holding the scorer fixed, MEntA's question--answer pairs yield higher AUCs under both scoring rules. Question formulation and response scoring both influence membership inference even when the factual targets are shared.

\topic{Query order and refusal scoring.}On the 3,403 documents with all 30 native IA questions available, we compute the expected AUC of two uniformly sampled questions as in Appendix~\ref{app:baseline}. When IA uses its first two questions in generation order, assigning shared targets narrows the macro-average AUC gap between RAGossip and IA by 0.1347. With random selection, the gap narrows by 0.0504.

We also apply the full-sentence refusal check to MEntA in both settings. On all 3,587 documents, RAGossip exceeds MEntA$^+$ by 0.0014 in macro-average AUC under shared factual targets. The paired confidence interval includes zero.

\topic{Review of factual targets and questions.}On the stratified sample of 120 documents from Section~\ref{sec:protocols}, two local model reviewers and two external models, Gemini and Claude, independently assess whether the source excerpts fully support the annotations and whether each question preserves the intended attribute and its necessary qualifiers. We compute source support on the 237 excerpts assessed by all four reviewers.

As Table~\ref{tab:famir-review} shows, all four reviewers agree that the questions from all three methods preserve the intended attribute for 145 of the 240 targets. Some questions omit a comparison condition or change the required numerical precision.

\par\smallskip\noindent
\begin{pairedtable}
\centering
\caption{Cross-scoring under shared factual targets}
\label{tab:cross-scores}
\footnotesize
\setlength{\tabcolsep}{1.05pt}
\renewcommand{\arraystretch}{1.05}
\begin{tabular*}{\linewidth}{@{\extracolsep{\fill}}lrrrr@{}}
\toprule
QA source & Fact coverage $C$ & MEntA & $\Delta$AUC & Paired 95\% CI \\
\midrule
RAGossip & \textbf{0.9563} & 0.8401 & $+0.1162$ & $[0.1048, 0.1279]$ \\
MEntA & \textbf{0.9623} & 0.9048 & $+0.0575$ & $[0.0484, 0.0666]$ \\
\bottomrule
\end{tabular*}
\par\vspace{3pt}\raggedright\footnotesize
Each row holds question--answer pairs fixed across scorers on the 3,587 paired documents in Fig.~\ref{fig:famir}. $\Delta$AUC is the macro-average AUC of fact coverage $C$ alone minus that of the MEntA scorer.
\par
\end{pairedtable}%
\hfill%
\begin{pairedtable}
\centering
\caption{Model review of FaMIR annotations and questions}
\label{tab:famir-review}
\footnotesize
\setlength{\tabcolsep}{1.1pt}
\renewcommand{\arraystretch}{1.05}
\begin{tabular*}{\linewidth}{@{\extracolsep{\fill}}lrrrr@{}}
\toprule
Criterion & $n$ & Local pair & External pair & All four \\
\midrule
Source support & 237 & 80.6\% & 82.3\% & 79.7\% \\
\midrule
IA & 240 & 91.2\% & 88.8\% & 86.7\% \\
MEntA & 240 & 73.3\% & 80.4\% & 71.2\% \\
RAGossip & 240 & 70.4\% & 79.2\% & 69.6\% \\
All three methods & 240 & 65.4\% & 66.7\% & 60.4\% \\
\bottomrule
\end{tabular*}
\par\vspace{3pt}\raggedright\footnotesize
Each rate requires confirmation by every model in the column. The first row assesses source support. The remaining rows assess whether questions preserve the target attribute. External model names follow the identifiers reported by the API provider.
\par
\end{pairedtable}
\end{document}